\documentclass[aps,prl,twocolumn,superscriptaddress,nofootinbib]{revtex4-2}
\usepackage{amsmath,amssymb,graphicx,bm}
\usepackage{hyperref}
\usepackage{booktabs}
\hypersetup{colorlinks=true,linkcolor=blue,citecolor=blue,urlcolor=blue}
\usepackage{orcidlink}

\begin{document}

\title{Black Hole Greybody Factors as  Fermi-Dirac from Quantum Chaos}

\author{Dimitrios Giataganas\,\orcidlink{0000-0003-2003-3902}}
\affiliation{Department of Physics, National Sun Yat-sen University, Kaohsiung 80424, Taiwan}
\affiliation{Physics Division, National Center for Theoretical Sciences, Taipei 10617, Taiwan}
\author{Alex Kehagias\,\orcidlink{0000-0001-6080-6215}}
\affiliation{Physics Division, National Technical University of Athens, 15780 Zografou Campus, Athens, Greece}
\author{Antonio Riotto\,\orcidlink{0000-0001-6948-0856}}
\affiliation{D\'epartement de Physique Th\'eorique and Gravitational Wave Science Center (GWSC), Universit\'e de Gen\`eve, 24 quai E.~Ansermet, CH-1211 Geneva, Switzerland}

\begin{abstract}
\noindent
We uncover a connection between black hole greybody factors, quantum chaos at photon rings and the thermal origin of quasinormal modes. In the eikonal limit, the greybody factor turns out to be  a Fermi--Dirac distribution whose temperature is associated with the Lyapunov exponent of the photon ring such that the quantum chaos bound is saturated. We find agreement with numerical greybody factors of Schwarzschild and Kerr black holes to within a few percentage points even at the quadrupole. For near-extremal Kerr, the induced temperature approaches the Hawking temperature, and the Fermi--Dirac distribution emerges from properly resumming the tower of zero-damped modes excited by a plunging particle.  Finally, we derive a closed-form resummation of the leading high-frequency oscillations of the absorption cross section, providing a thermal interpretation of their damping.

\end{abstract}

\maketitle

\hspace{-0.65cm}
\textbf{ \emph{Introduction.}}  A black hole interacts with radiation in two closely related ways. It rings, with a discrete set of complex quasinormal mode (QNM) frequencies determined by its mass, angular momentum and charge~\cite{Berti:2025hly}. It also scatters radiation, absorbing a fraction of the incident energy flux described by the greybody factor
$\Gamma(\Omega)$. The latter shapes the Hawking spectrum
~\cite{Hawking:1975vcx,Page:1976df} and, as recently realized, can leave an imprint on the ringdown spectrum~\cite{Oshita:2023cjz,Rosato:2026moe}. Its stability under small deformations of the scattering potential~\cite{Rosato:2024arw} offers new possibilities for ringdown tests of general relativity~\cite{Rosato:2026apq}.
At large multipole, the greybody factor near the absorption
edge can be expressed in terms of the fundamental QNM
alone~\cite{Konoplya:2024lir,Konoplya:2024vuj,
Huang:2025rxx,Konoplya:2026qql}, a relation known as the greybody--QNM correspondence.

In this Letter we derive the greybody factor for black holes from first principles of the local dynamics of the photon ring and uncover
its connection to quantum chaos and the origin of the  greybody-QNM correspondence. 
 
The Maldacena--Shenker--Stanford bound constrains the Lyapunov exponent governing the growth of thermal out-of-time-order correlators to
$\lambda_L\leq 2\pi T/\hbar$~\cite{Maldacena:2015waa}, with $k_B=1$. The bound remains nontrivial in the classical limit when $T$ scales linearly with $\hbar$, as does the Hawking temperature. The unstable null orbits of the photon ring are characterized by a Lyapunov exponent $\lambda$~\cite{Cardoso:2008bp}. Recently, their instability was shown to admit a quantum thermal interpretation for equatorial photon orbits of Schwarzschild and Kerr black holes
~\cite{Giataganas:2026ctn,Giataganas:2026fop}. In the Penrose limit, a probe string develops an induced Rindler horizon with surface gravity $\lambda$, which also governs its unstable transverse fluctuations. The corresponding Unruh temperature saturates the quantum chaos bound ~\cite{Giataganas:2026ctn,Giataganas:2026fop},
\begin{equation}
T_{\rm ind}=\frac{\hbar\lambda}{2\pi} .
\label{Tind}
\end{equation}
Here we show that the radial dynamics near the photon ring generates a Rindler boost in phase space. The resulting Boltzmann ratio of reflected to transmitted fluxes, together with flux conservation, yields a Fermi--Dirac absorption edge at $T_{\rm ind}$, in general different from the Hawking temperature. We test this prediction numerically and connect it to the resummed tower of zero-damped modes excited by a plunge into near-extremal Kerr~\cite{GKR:2026memory}. Finally, we resum the leading high-frequency oscillations of the absorption cross section, obtaining a universal closed-form expression and uncovering their thermal interpretation.   We set $\hbar=1$ henceforth.

\vskip 0.1cm
\hspace{-0.65cm}
\textbf{ \emph{Zooming in on the photon ring: Rindler space.}}
Consider first a Schwarzschild black hole of mass $M$. After separation of the angles, a massless perturbation $\Phi(t,r_*)$ of multipole $\ell$ obeys
\begin{equation}
\big(\partial_t^2-\partial_{r_*}^2+V(r_*)\big)\Phi=0 ,
\label{master}
\end{equation}
with $r_*$ the tortoise coordinate. At large $\ell$ the potential peaks
at the photon ring, $r=3M$. Zooming onto the peak, $y=r_*-r_{*c}$ with
$r_{*c}$ its position and $|y|\ll M$, the potential is an inverted
parabola,
\begin{equation}
V\simeq\mu^2-\tfrac12|V_c''|\,y^2 ,
\label{Vpeak}
\end{equation}
with $\mu^2=V(r_{*c})$, so that $\mu\simeq(\ell+\tfrac12)\Omega_c$, with \(\Omega_c=(3\sqrt3 M)^{-1}\) at large $\ell$. Primes here denote differentiation with respect to
$r_*$.  
Waves near the top of the barrier oscillate at the large frequency $\mu$ and are modulated slowly. Writing $\Phi=e^{-i\mu t}\varphi(t,y)$ and dropping $\partial_t^2\varphi$, which is suppressed by $\lambda/\mu=O(1/\ell)$, Eq.~(\ref{master}) becomes a Schr\"odinger equation,
\begin{equation}
i\partial_t\varphi=H\varphi,\qquad H=\frac{p^2}{2\mu}-\frac12\mu\lambda^2y^2,\qquad \lambda=\frac1\mu\sqrt{\frac{|V_c''|}{2}} ,
\label{IHO}
\end{equation}
with $p=-i\partial_y$. This is an inverted harmonic oscillator.  
Along the unstable direction, classical displacements from the fixed point grow as $e^{\lambda t}$. The rate $\lambda=1/(3\sqrt3M)$ is the Lyapunov exponent of the ring~\cite{Cardoso:2008bp}.

\begin{figure*}[t]
\centering
\includegraphics[width=0.95\textwidth]{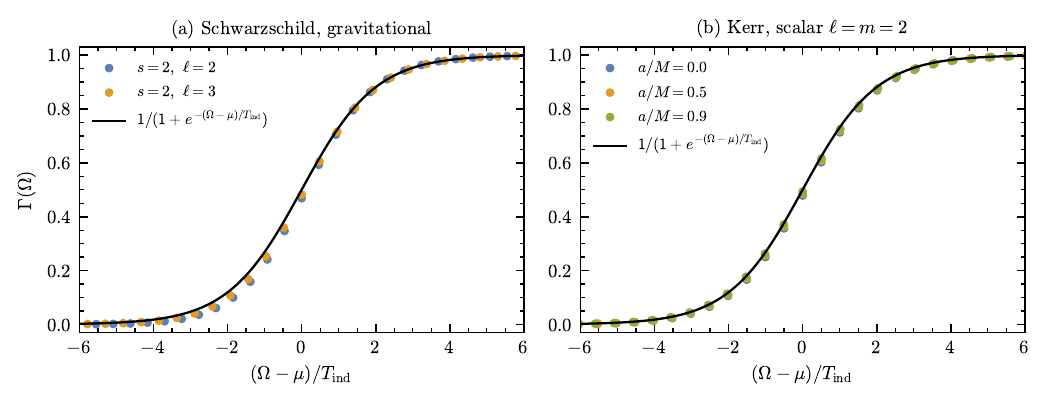}
\caption{Numerical greybody factors (dots) and
Eq.~\eqref{main} (solid curve), plotted against $(\Omega-\mu)/T_{\rm ind}$, with
$\mu=\operatorname{Re}\omega_0$ for each mode and $T_{\rm ind}=\lambda/(2\pi)$ determined independently from the photon orbit. (a) Gravitational perturbations of Schwarzschild, $\ell=2,3$.
(b) Scalar perturbations of Kerr, $\ell=m=2$, for $a/M=0,0.5,0.9$, using the Lyapunov exponent of the
prograde equatorial photon orbit.} 
\label{fig1}
\end{figure*}

The Rindler space appears in the light-cone variables of phase space,
\begin{equation}
U=\frac{p+\mu\lambda y}{\sqrt{2\mu\lambda}},\qquad V=\frac{p-\mu\lambda y}{\sqrt{2\mu\lambda}},\qquad [U,V]=i .
\label{[UV]}
\end{equation}
In terms of them 
\begin{equation}
    H=\frac\lambda2(UV+VU), \label{HUV}
\end{equation}
and the equations of motion read $\dot U=\lambda U$ and $\dot V=-\lambda V$, with solutions that grow and decay exponentially, respectively. This is the flow generated by the boost Killing vector $\lambda(U\partial_U-V\partial_V)$ of the two-dimensional Minkowski metric $ds^2=-dU\,dV$. In the wedge $U>0>V$ set $U=\rho\,e^{\lambda t}$ and $V=-\rho\,e^{-\lambda t}$. Then
\begin{equation}
ds^2=-dU\,dV=-\lambda^2\rho^2\,dt^2+d\rho^2 .
\label{rindler}
\end{equation}
Schwarzschild time generates a Rindler boost of rapidity $\lambda t$ and surface gravity $\lambda$.
The horizon $UV=0$ consists of the stable and unstable manifolds of the photon orbit, which lies at the
bifurcation point. Euclidean regularity under $t\to-i\tau$ requires $\tau\sim\tau+2\pi/\lambda$,
recovering Eq.~\eqref{Tind}. This phase-space construction extends to non-vacuum geometries with
a nondegenerate unstable photon orbit (SM1).

The wave modes are Rindler modes as well. In the $U$ representation, $V=-i\partial_U$ and $H=-i\lambda(U\partial_U+\frac12)$, whose eigenfunctions are $U^{-1/2+iE/\lambda}$. For a wave of frequency $\Omega$, $\Phi\propto e^{-i\Omega t}$, the Rindler energy is $E=\Omega-\mu$. In the $y$ representation, with $\xi=(2\mu\lambda)^{1/2}y$, the stationary equation $H\varphi=E\varphi$ is the Weber equation
\begin{equation}
\frac{d^2\varphi}{d\xi^2}+\Big(\varepsilon+\frac{\xi^2}{4}\Big)\varphi=0,\qquad \varepsilon=\frac{\Omega-\mu}{\lambda} ,
\label{weber}
\end{equation}
where $\varepsilon$ is the frequency detuning in units of $\lambda$, measured from the top of the barrier.   
For Kerr, the separated Teukolsky equation admits an analogous reduction near the barrier maximum in the
eikonal limit~\cite{Teukolsky:1973ha,Yang:2012he}. The angular quantization conditions determine $\mu$,
while $\lambda$ is the Lyapunov exponent of the associated spherical photon orbit.

\begin{figure*}[t]
\centering
\includegraphics[width=0.95\textwidth]{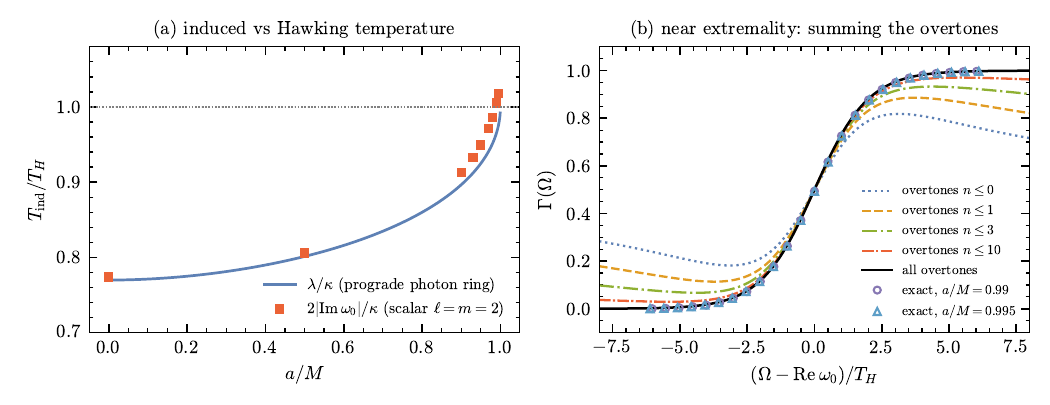}
\caption{(a) Induced temperature of the prograde photon ring in units of the Hawking temperature, from the Lyapunov exponent (line) and from the exact scalar $\ell=m=2$ QNM (squares), as a function of the spin. Both approach unity at extremality. (b)  Near-extremal Kerr greybody factor for the scalar $\ell=m=2$
mode. Coloured curves show Eq.~(\ref{ML}) summed over pole pairs
through the indicated $n$. The black curve is the complete sum.
Open symbols show the numerical results for $a/M=0.99$ and $0.995$.}
\label{fig2}
\end{figure*}

\vskip 0.1cm
\hspace{-0.65cm}
\textbf{ \emph{Scattering in Rindler space.}} 
The waves on either side of the photon ring are Rindler modes.
Defining $\nu_\pm=-1/2\pm i\varepsilon$, the two asymptotic
solutions of Eq.~\eqref{weber} at large $|\xi|$ behave as
$|\xi|^{\nu_\pm}e^{\pm i\xi^2/4}$. For incidence from the left, the exact solution with only a transmitted wave on the right is the parabolic cylinder function $D_{\nu_+}(e^{-i\pi/4}\xi)$, which is proportional to $\xi^{\nu_+}e^{i\xi^2/4}$ as $\xi\to+\infty$ and is therefore purely outgoing. Its connection formula at $\xi\to-\infty$ obtained by the standard matching conditions, gives an incident and a reflected wave, the latter with coefficient $e^{i\pi\nu_+}=-i e^{-\pi\varepsilon}$ relative to the transmitted wave. This analytic continuation is analogous to that underlying the Unruh effect~\cite{Unruh:1976db} and fixes the ratio of reflected to transmitted probabilities,
\begin{equation}
\frac{|R|^2}{|T|^2}=e^{-2\pi\varepsilon}=e^{-(\Omega-\mu)/T_{\rm ind}}.
\label{ratio}
\end{equation}
This is a Boltzmann factor at the induced temperature~(\ref{Tind}). The second condition is conservation of flux,
\begin{equation}
|T|^2+|R|^2=1 .
\label{flux}
\end{equation}
Together, Eqs.~(\ref{ratio}) and~(\ref{flux}) give
\begin{equation}
\Gamma(\Omega)=|T|^2=\frac{1}{1+e^{-(\Omega-\mu)/T_{\rm ind}}}\;.
\label{main}
\end{equation}
The reflection probability, $|R|^2=[1+e^{(\Omega-\mu)/T_{\rm ind}}]^{-1}$, has the Fermi--Dirac form observed numerically in the ringdown spectrum of rapidly rotating Kerr black holes~\cite{Oshita:2022pkc}.
The orbital instability smears the absorption edge over a frequency scale $T_{\rm ind}$.

Equation~\eqref{main} also follows by linearizing the exponent of the first-order WKB transmission
probability about $\Omega=\mu$~\cite{Konoplya:2024lir}.
The Rindler description identifies the physical origin of its width, connects it to quantum chaos
and allows the resummation of absorption oscillations derived below.

The Fermi--Dirac form follows from the positive-flux normalization~\eqref{flux}, independently of field
statistics. In the bosonic Unruh effect, the same Boltzmann ratio combined with $|\alpha|^2-|\beta|^2=1$ gives instead a Bose--Einstein distribution.

The QNMs are the poles of $T$ and $R$, where there is no incident wave. Since $1/\Gamma(\frac12-i\varepsilon)=0$ at $\varepsilon=-i(n+\frac12)$, one finds~\cite{Schutz:1985km,Iyer:1986np}
\begin{equation}
\omega_n=\mu-i\lambda\Big(n+\frac12\Big)=\mu-2\pi i\,T_{\rm ind}\Big(n+\frac12\Big).
\label{qnm}
\end{equation}
For fixed $n$ in the eikonal limit, these frequencies coincide with the lower-half-plane poles of the analytically continued Fermi--Dirac profile. Their offsets from $\mu$ have precisely the fermionic Matsubara spacing at temperature $T_{\rm ind}$.
At this order, the fundamental mode determines $\mu\simeq\operatorname{Re}\omega_0$ and $T_{\rm ind}\simeq|\operatorname{Im}\omega_0|/\pi$, which is the content of the greybody--QNM correspondence~\cite{Konoplya:2024lir,Konoplya:2024vuj}.

\vskip 0.1cm
\hspace{-0.75cm}
\textbf{ \emph{Comparison with the exact greybody factors.}}
We compute $\Gamma(\Omega)$ by integrating the Regge--Wheeler equation for gravitational perturbations
of Schwarzschild and the Teukolsky equation for scalar perturbations of Kerr, imposing ingoing horizon
boundary conditions. We obtain $\mu=\operatorname{Re}\omega_0$ from Leaver's continued fraction~\cite{Leaver:1985ax}
and $T_{\rm ind}$ independently from the photon orbit (SM1 and SM2).

Fig.~\ref{fig1} shows that the maximum absolute deviations from Eq.~\eqref{main} are very small; of magnitude of $10^{-2}$ for gravitational Schwarzschild perturbations with $\ell=2,3$, respectively, and decrease for the scalar Kerr quadrupole as $a/M$ increases from $0$ to $0.9$.  For all three Schwarzschild modes, the linearized exponent gives smaller maximum absolute errors than the quadratic WKB exponent of Refs.~\cite{Schutz:1985km,Iyer:1986np,Konoplya:2024lir}.

For scalar Kerr perturbations, flux conservation gives $|R|^2+(1-m\Omega_H/\Omega)|\widetilde T|^2=1$,
where $\Omega_H$ is the horizon angular velocity and $\widetilde T$ the horizon wave amplitude. Below the superradiant threshold, $\Gamma<0$, formally changing the fermionic normalization into a bosonic one~\cite{Konoplya:2024vuj}. Eq.~\eqref{main} applies near the edge provided $\mu-m\Omega_H\gg T_{\rm ind}$. This condition holds in the equatorial eikonal limit and for the scalar modes considered here, but fails for the gravitational quadrupole at high spin, where the absorption edge approaches the
superradiant threshold.

\begin{figure*}[t]
\centering
\includegraphics[width=0.85\textwidth]{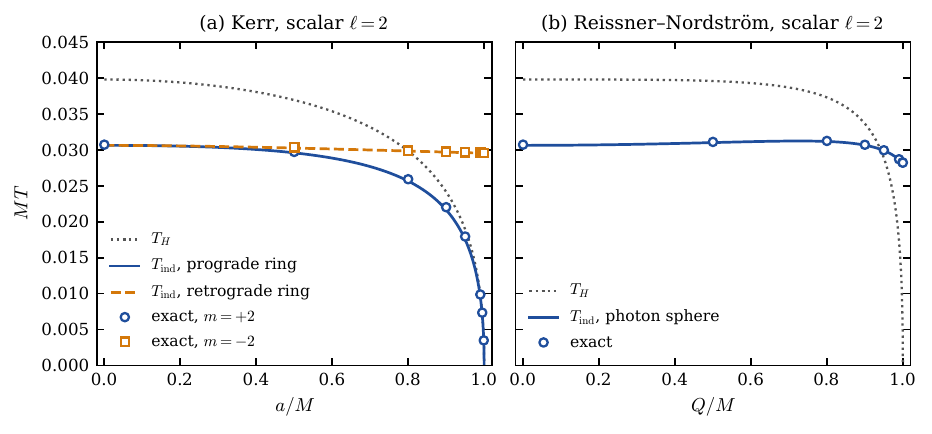}
\caption{The greybody factors are  computed numerically exactly with no information on the photon ring or on the quasinormal modes, and the associated Fermi-Dirac temperature is read off from the numerical result. It is compared with the induced temperature $T_{\rm ind}$ of the photon ring (solid and dashed) and the Hawking temperature $T_H$ (dotted). For $m=+2$ only frequencies above the superradiant threshold are used. Analytic and numerical results match to great accuracy.  
}
\label{fig3}
\end{figure*}

\vskip 0.1cm
\hspace{-0.65cm}
\textbf{ \emph{Near extremality: summing all the overtones.}}
As $a\to M$ the prograde photon ring falls into the near-horizon throat, and the induced temperature approaches the Hawking temperature $T_H=\kappa/2\pi$, see Fig.~\ref{fig2}(a). The geodesic $\lambda/\kappa$ is $0.965$ at $a/M=0.99$, and the QNM value $2|{\rm Im}\,\omega_0|/\kappa$ is $1.005$. The overtones become the equally spaced tower of zero-damped modes~\cite{Hadar:2014dpa,Yang:2013uba},
\begin{equation}
\omega_n=\frac{m}{2M}-i\kappa\,(n+\Delta),
\label{tower}
\end{equation}
where $\Delta$ is the near-horizon conformal weight,
with $\operatorname{Re}\Delta=1/2$ for the principal
families. Near extremality $\kappa\simeq\epsilon/2M$ is the leading surface gravity, $\epsilon=\sqrt{1-a^2/M^2}\ll1$, and the fundamental frequency is $\omega_0=\mu-i\kappa/2$ with $\mu=m/2M+\kappa\,{\rm Im}\,\Delta$. The spacing of the tower is set by $\kappa$.

Which overtones are excited depends on the source. Consider a particle plunging from the innermost region of the throat~\cite{Hadar:2014dpa}. The conformal symmetry of the throat maps a circular orbit there into the plunge, and the map turns the throat time into $e^{-\kappa u}$ at null infinity: the source becomes an exponential of an exponential. At leading order, the resummed gravitational QNM
contribution to the outgoing curvature waveform of a given family $(\ell,m)$ at null infinity takes the form~\cite{Hadar:2014dpa}
\begin{equation}
\psi(u)=A\,e^{-i\omega_0u}\exp\!\big(-iB\,e^{-\kappa u}\big),\qquad B=\frac{3m}{4\epsilon},
\label{plunge}
\end{equation}
where $u$ is the retarded time measured from the reference time of the plunge solution, $m>0$ and $A$ is the amplitude of the fundamental mode. Expanding the exponential,
\begin{equation}
\psi(u)=\sum_{n=0}^\infty c_n\,e^{-i\omega_nu},\qquad c_n=A\,\frac{(-iB)^n}{n!},
\label{cn}
\end{equation}
so the whole tower~(\ref{tower}) is excited, with factorial coefficients.  The largest individual terms occur near $n\simeq Be^{-\kappa u}$. Consequently, progressively higher overtones contribute at earlier times, with substantial cancellations when $Be^{-\kappa u}\gg1$.

\begin{figure*}[t]
\centering
\includegraphics[width=0.85\textwidth]{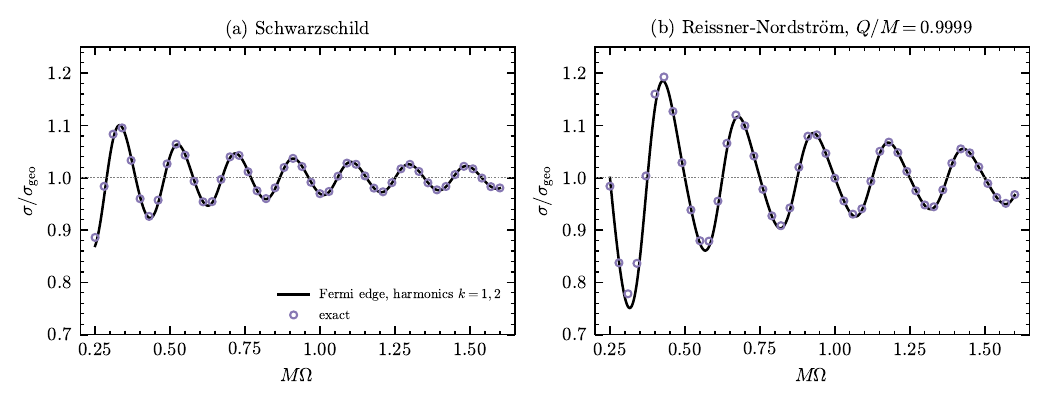}
\caption{Absorption cross section of a massless scalar in units of $\sigma_{\rm geo}$. Symbols show the numerical partial-wave sums, while curves show the prediction of Eq.~\eqref{dHvA11} retaining only the first two harmonics ($k=1,2$), which already capture the dominant oscillations.
The residual differences include higher harmonics and subleading corrections in the high-frequency expansion. (a) Schwarzschild,
$\lambda/\Omega_c=1$. (b) Reissner--Nordstr\"om with $Q/M=0.9999$, $\lambda/\Omega_c=0.707$. 
  }
\label{figS2}
\end{figure*}

The spectrum follows by summing first. With $y=e^{-\kappa u}$,
\begin{align}
\psi(\omega)&=\int_{-\infty}^\infty du \,e^{i\omega u}\psi(u)=\frac A\kappa\int_0^\infty\!dy\,y^{w-1}e^{-iBy}\nonumber\\
&=\frac A\kappa\,\Gamma(w)\,(iB)^{-w},
\label{fourier}
\end{align}
with $w=-i(\omega-\omega_0)/\kappa$. The poles of $\Gamma(w)$, at $w=-n$, are the overtones~(\ref{tower}). The Fourier transform of the complete sum is a single Gamma function. For the principal families $w=\frac12-i(\omega-\mu)/\kappa$. Using $|\Gamma(\frac12+i\nu)|^2=\pi/\cosh\pi\nu$ and $|(iB)^{-w}|^2=B^{-1}e^{-\pi(\omega-\mu)/\kappa}$,
\begin{equation}
|\psi(\omega)|^2=\frac{2\pi|A|^2}{\kappa^2B}\,\frac{1}{1+e^{(\omega-\mu)/T_H}},\qquad T_H=\frac{\kappa}{2\pi}.
\label{FDplunge}
\end{equation}
The normalized curvature spectrum thus has the same decreasing Fermi--Dirac profile as the reflection probability, with Hawking temperature $T_H$ and chemical potential $\mu=\operatorname{Re}\omega_0$. Eq.~\eqref{FDplunge} derives, in the leading plunge model, the form proposed in Ref. \cite{Oshita:2022pkc}. Its fermionic Matsubara frequencies, $\mu-2\pi iT_H(n+\frac12)$, are the tower~(\ref{tower}). Keeping only the overtones up to some $n$ replaces $e^{-iBy}$ in Eq.~(\ref{fourier}) by a polynomial, and the Fermi--Dirac form is lost.

The agreement extends to the amplitudes themselves. As shown in the supplemental material SM3, the Fourier transform
of the resummed plunge waveform and the reflection amplitude of the inverted oscillator are governed
by the same integral,
\begin{equation}
\psi(\omega)= \frac{\sqrt{2\pi}\,A}{\kappa\sqrt B}B^{i\varepsilon_H}R(\varepsilon_H),
\qquad
\varepsilon_H=\frac{\omega-\mu}{\kappa}.
\label{amplitudeidentity}
\end{equation}
Since $B^{i\varepsilon_H}$ is a phase and $\lambda/\kappa\to1$, the normalized plunge spectrum
coincides with the photon-ring reflectivity to leading order across the edge.
 
The Fermi--Dirac edge in Eq.~(\ref{main}) admits a partial-fraction expansion whose lower-half-plane poles coincide, at this order, with the QNM tower. Writing $x=(\Omega-\mu)/T_{\rm ind}$, we obtain
\begin{equation}
\Gamma(\Omega)=\frac12+\sum_{n=0}^{\infty}\frac{2x}{x^2+\pi^2(2n+1)^2}.
\label{ML}
\end{equation}
Each term combines the poles $\omega_n$ and $\omega_n^*$. Every finite sum tends to $1/2$ as $|x|\to\infty$, so the complete series is needed to recover both
tails of the Fermi--Dirac distribution. Fig.~\ref{fig2}(b) compares successive truncations with the complete
profile and with the independently computed scalar $\ell=m=2$ greybody factors. Keeping only the fundamental mode, or the overtones up to $n=1,3,10$, gives a wrong greybody factor away from the edge, while the complete tower reproduces the exact result at $a/M=0.99$ and $0.995$,  with $T_{\rm ind}\to T_H$ and $\mu={\rm Re}\,\omega_0$. Near extremality the exact greybody factor becomes a universal function of $(\Omega-\mu)/T_H$. As in the radiation of the plunging particle, Eq.~(\ref{FDplunge}), all overtones are fundamental, and their sum is a Fermi--Dirac distribution at $T_H$.

\vskip 0.1cm
\hspace{-0.55cm}
\textbf{\emph{Photon ring versus horizon.}}  
Near extremality the prograde ring falls into the throat and $T_{\rm ind}\to T_H$. One may therefore ask whether the width of the Fermi edge is set by the horizon, or whether near-extremality alone forces $T_H$. The two can be separated by black holes whose photon ring stays outside the throat as $T_H\to0$. The cleanest is Reissner--Nordstr\"om.  It is static and spherically symmetric, so there is no superradiance and no ambiguity in assigning a photon orbit to a mode, and a single geometric Lyapunov exponent $\lambda$ controls the leading eikonal dynamics. For extremal Reissner--Nordstr\"om, $r_c=2M$ and $T_{\rm ind}=1/(8\sqrt{2}\pi M)$, while $T_H=0$. Similarly, the retrograde Kerr photon orbit approaches $r_c=4M$ with finite Lyapunov exponent. Fig.~\ref{fig3} shows the width of the Fermi edge obtained by the exact greybody factors of the scalar $\ell=2$ modes. It follows $T_{\rm ind}$  for Reissner--Nordstr\"om and for the retrograde Kerr modes. Thus it shows that the temperature $T_{\rm ind}$ obtained by radial instability of the photon orbit  controls the absorption width.

\vskip 0.1cm
\hspace{-0.65cm}
\textbf{\emph{ Universal absorption oscillations.}}
\noindent
Our result also gives a thermal interpretation of the universal high-frequency absorption cross section  of black
holes.  For a massless scalar on a four-dimensional, asymptotically flat, static and spherically symmetric black hole with a single unstable photon sphere, the eikonal edges satisfy $\mu_\ell\simeq(\ell+\tfrac12)\Omega_c$, where $\Omega_c$ is the angular velocity of the photon ring. At fixed incident frequency $\Omega$, Eq.~\eqref{main} thus weights each multipole as a Fermi--Dirac level of degeneracy $(2\ell+1)$. As $\Omega$ increases, successive partial waves open and the absorption cross section $\sigma_{\rm abs}=(\pi/\Omega^2)\sum_{\ell=0}^{\infty}
(2\ell+1)\Gamma_\ell(\Omega)$ oscillates about the geometric capture cross section $\sigma_{\rm geo}=\pi/\Omega_c^2$. We find that
Poisson resummation over $(\ell+\tfrac12)$ gives a closed formula, for $\Omega\gg\Omega_c$,
\begin{eqnarray} \label{dHvA11}
\frac{\sigma_{\rm abs}}{\sigma_{\rm geo}}-1
&=&4\sum_{k=1}^{\infty}(-1)^k \frac{X_k}{\sinh X_k}\,\frac{\sin(2\pi k\Omega/\Omega_c)}{2\pi k\Omega/\Omega_c}+\mathcal O\!\left(\frac{\Omega_c^2}{\Omega^2}\right)\nonumber\\
  &=&\frac{2\pi T_{\rm ind}}{\Omega}\frac{\vartheta_3'(\pi\Omega/\Omega_c,q)}
{\vartheta_3(\pi\Omega/\Omega_c,q)}  +\mathcal O\!\left(\frac{\Omega_c^2}{\Omega^2}\right),
\end{eqnarray}
where $X_k=2\pi^2 k T_{\rm ind}/\Omega_c$ and $\vartheta_3$ is the Jacobi theta function with $q=e^{-\pi\lambda/\Omega_c}$.  Intriguingly, the appearance of such a function is typical in string theory, possibly related to the stringy interpretation of the induced temperature $T_{\rm ind}$ \cite{Giataganas:2026ctn,Giataganas:2026fop}. The  Fermi--Dirac edge \eqref{main} explains the origin of the oscillation period and amplitude through the Lifshitz--Kosevich factor familiar from de~Haas--van~Alphen oscillations~\cite{lifshitz1956theory}. The orbital frequency $\Omega_c$ determines the oscillation period, while $\lambda/\Omega_c$ fixes the relative harmonic amplitudes. Figure~\ref{figS2} compares the obtained formulas with numerical results, and shows that the first two harmonics already capture the dominant oscillations of the Schwarzschild and near-extremal Reissner--Nordstr\"om absorption cross sections. Eq.~\eqref{dHvA11} recovers the empirical formula of Ref.~\cite{Sanchez:1977si}. Expanding it in exponentials,  the $n=0$ term is the contribution of the first Regge pole to each harmonic, found in Refs.~\cite{Decanini:2011xi,Decanini:2011xw}. See SM4 and SM5 for further implications of the cross section formula.

\vskip 0.1cm
\hspace{-0.65cm}
\textbf{ \emph{Conclusions.}}
\noindent
The greybody factor of a black hole is the transmission probability through a Rindler space hidden in its photon ring. The  boost rate or surface gravity of this Rindler space is the Lyapunov exponent of the ring. The induced temperature $T_{\rm ind}=\hbar\lambda/2\pi$, which saturates the chaos bound for the ring, fixes the width of the Fermi edge, while the top of the barrier fixes its position. The Fermi--Dirac form is dictated by flux conservation, not by the spin of the field. The QNMs are the fermionic Matsubara frequencies of the distribution, which explains why greybody factors can be computed from the fundamental mode and why they are less sensitive than the overtones to small deformations of the potential~\cite{Konoplya:2024lir}. Near extremality the prograde Kerr photon ring merges with the horizon, $T_{\rm ind}\to T_H$, and the greybody factor, like the radiation of a plunging particle, is recovered only by summing the whole tower of overtones. 
Furthermore, resumming the universal high-frequency oscillations of the black hole absorption cross section yields a closed form for the damping of each harmonic, with the same Lifshitz–Kosevich factor that governs magnetization oscillations in a metal as Landau levels cross the Fermi energy. We expect our results to hold for any black hole with a single barrier.

\vskip1cm
\centerline{\it Acknowledgments}
\vskip 0.2cm
\noindent
We thank Paolo Pani for interesting discussions on the draft. A.R. thanks  the National Technical University of Athens for the kind hospitality.  D.G.\ acknowledges support from the National Science and Technology Council (NSTC) of Taiwan with the Young Scholar Columbus Fellowship grant 114-2636-M-110-004 and 115-2112-M-110-010. A.R.\ acknowledges support from the Swiss National Science Foundation (project number CRSII5\_213497). Large language models (Claude and ChatGPT) were used for editorial assistance and language polishing.

\bibliography{greybody_chaos2}


\clearpage

\appendix

\onecolumngrid

\begin{center}
{\large\bf Supplemental Material}
\end{center}

\setcounter{equation}{0}\setcounter{figure}{0}\setcounter{table}{0}\setcounter{section}{0}
\renewcommand{\theequation}{S\arabic{equation}}
\renewcommand{\thefigure}{S\arabic{figure}}
\renewcommand{\thetable}{S\arabic{table}}
\renewcommand{\thesection}{S\Roman{section}}
\renewcommand{\theHequation}{supp.\arabic{equation}}
\renewcommand{\theHfigure}{supp.\arabic{figure}}
\renewcommand{\theHtable}{supp.\arabic{table}}

\noindent
This Supplemental Material defines the induced temperature $T_{\rm ind}$ used in the Letter, following Ref.~\cite{Giataganas:2026ctn}. It gives its value for a Kerr black hole of any spin, discusses its dependence on the spin of the perturbing field. It  derives the relation between the reflection amplitude of the photon-ring barrier and the Fourier transform of the resummed plunge waveform. It also derives the absorption cross section of Eq.~\eqref{dHvA11}. We set $G=c=\hbar=k_B=1$.

\section{SM1. The induced temperature}

\paragraph*{Circular null orbits.} Consider a stationary, axisymmetric metric with reflection symmetry about the equatorial plane,
\begin{equation}
ds^2=g_{tt}\,dt^2+2g_{t\phi}\,dt\,d\phi+g_{\phi\phi}\,d\phi^2+g_{rr}\,dr^2+g_{\theta\theta}\,d\theta^2 ,
\end{equation}
with all components evaluated at $\theta=\pi/2$. An equatorial circular null geodesic at $r=r_c$, with angular velocity $\Omega_c=d\phi/dt$, must be null and must feel no radial force:
\begin{equation}
g_{tt}+2\Omega_c g_{t\phi}+\Omega_c^2g_{\phi\phi}=0,\qquad g_{tt}'+2 \Omega_c g_{t\phi}'+\Omega_c ^2g_{\phi\phi}'=0,
\label{circ}
\end{equation}
where primes denote derivatives with respect to $r$ evaluated at $r_c$. Along the unstable direction, nearby null geodesics depart from the circular orbit as $\delta r\propto e^{\lambda t}$ in the Killing time of the asymptotic observer, with Lyapunov exponent
~\cite{Giataganas:2026ctn}  
\begin{equation}
\lambda^2=\frac{g_{tt}''+2\Omega_c\,g_{t\phi}''+\Omega_c^2\,g_{\phi\phi}''}{2\,g_{rr}}\bigg|_{r_c}.
\label{lyap}
\end{equation}

\paragraph*{Penrose limit and string probe.} Zooming onto the orbit is made precise by the Penrose limit~\cite{Giataganas:2024hil}. Around the circular null geodesic, with affine parameter $u$ and $\dot t_0=dt/du$ along it, the geometry becomes a plane wave in Brinkmann coordinates $(u,v,x_1,x_2)$. Its profile is a quadratic form $A_{ij}x^ix^j$ in the transverse coordinates. For the aligned four-dimensional vacuum Schwarzschild and Kerr plane-wave profile considered here, $A_{22}=-A_{11}$. The radial direction $x_1$ is the defocusing one, and its coefficient is fixed by the Lyapunov exponent,
\begin{equation}
A_{11}=\dot t_0^{\,2}\,\lambda^2 .
\end{equation}
A finite-tension string is a probe that, unlike a point particle, can straddle the orbit. Ref.~\cite{Giataganas:2026ctn} takes the Nambu--Goto string in static gauge,  $u=\tau/\dot t_0$, $x_2=\sigma$, the embedding
$v=x_1=0$ which solves the Nambu--Goto equations and gives
\begin{equation}
ds^2_{\rm ws}=-\frac{A_{11}}{\dot t_0^{\,2}}\,\sigma^2\,d\tau^2+d\sigma^2=-\kappa_{\rm ind}^2\,\sigma^2\,d\tau^2+d\sigma^2,\qquad
\kappa_{\rm ind}=\frac{\sqrt{A_{11}}}{\dot t_0}=\lambda .
\label{ws}
\end{equation}
This is two-dimensional Rindler space. Its horizon, $\sigma=0$, is the photon ring itself, and its surface gravity is $\kappa_{\rm ind}$.

\vskip 0.2cm
\paragraph*{Temperature.} Continuing to Euclidean time, $\tau=-i\tau_E$, the metric~(\ref{ws}) becomes $d\sigma^2+\kappa_{\rm ind}^2\sigma^2d\tau_E^2$, which is regular at $\sigma=0$ only if $\tau_E\sim\tau_E+2\pi/\kappa_{\rm ind}$. The string therefore sees an Unruh-type temperature,
\begin{equation}
T_{\rm ind}=\frac{\kappa_{\rm ind}}{2\pi}=\frac{\lambda}{2\pi}.
\label{STind}
\end{equation}
The exponent of the unstable orbit then equals $2\pi T_{\rm ind}$: the Maldacena--Shenker--Stanford bound $\lambda\le2\pi T$~\cite{Maldacena:2015waa} is saturated~\cite{Giataganas:2026ctn}. Two points should be kept in mind. First, $T_{\rm ind}$ is not the Hawking temperature; the two coincide for the prograde orbit near extremality, as shown below. Second, $T_{\rm ind}$ is measured in the Killing time of the asymptotic observer, which is the time in which QNM frequencies and greybody factors are defined.

Eqs.~(\ref{lyap})--(\ref{STind}) are obtained by null geodesics, so $T_{\rm ind}$ is the same for scalar, electromagnetic and gravitational perturbations at leading order in $1/\ell$. The spin $s$ of the field enters at the next order, through the $\ell$- and $s$-dependent terms of the potential.  Finite-multipole corrections depend on the spin $s$ of the perturbing field. Equation~\eqref{qnm} motivates the corresponding QNM estimate of the absorption width,
\begin{equation}
T_{\rm QNM}^{(\ell,s)}=\frac{|{\rm Im}\,\omega_0^{(\ell,s)}|}{\pi}=\frac{\lambda}{2\pi}\Big[1+O\big(\ell^{-1}\big)\Big],
\label{Tls}
\end{equation}
which follows from the QNM condition $\omega_n=\mu-i\lambda(n+\frac12)$, Eq.~(\ref{qnm}).  The geodesic value agrees with the QNM value to within $1$--$8\%$ already at $\ell=2$, and the agreement improves with $\ell$. The largest deviation is for gravitational perturbations of Schwarzschild at $\ell=2$, where the spin-dependent part of the Regge--Wheeler potential is largest. For Kerr, part of the deviation at high spin comes from using the equatorial orbit for $\ell=m=2$, whose eikonal orbit has $L_z/L\simeq0.8$ rather than $1$.

The Rindler structure of Eq.~\eqref{rindler} follows directly from the hyperbolic flow in the radial phase space and does not rely on the vacuum Einstein equations. In vacuum, the tracelessness of the Penrose tidal matrix, $A_{22}=-A_{11}$, ensures that the string worldsheet and the radial phase space have the same surface gravity, and hence the same Rindler  structure~\cite{Giataganas:2026ctn,Giataganas:2026fop}. 

\paragraph*{Reissner--Nordstr\"om black holes.}
In non-vacuum geometries the null Ricci contraction $R_{uu}$ can be nonzero, and the two tidal eigenvalues need not have equal magnitudes. For Reissner--Nordstr\"om $f(r)=1-2M/r+Q^2/r^2$, and we follow \cite{Giataganas:2024hil} here. The outer circular photon orbit lies at $r_c=(3M+\sqrt{9M^2-8Q^2})/2$.  Its orbital frequency and Lyapunov exponent satisfy
\begin{equation}
\Omega_c^2=\frac{f(r_c)}{r_c^2},\qquad \lambda^2=\Omega_c^2 \left(1-\frac{2Q^2}{r_c^2}\right).
\end{equation}
The Penrose-limit tidal eigenvalues are \cite{Giataganas:2024hil}
\begin{equation}
\frac{A_{11}}{\dot t_0^2}=\lambda^2,\qquad \frac{A_{22}}{\dot t_0^2}=-\Omega_c^2.
\end{equation}
Consequently, closely following \cite{Giataganas:2026fop} the straight string embedding gives $T_{\rm ws}=\Omega_c/(2\pi)$, whereas the radial instability determines the absorption temperature
\begin{equation}
T_{\rm ind}=\frac{\lambda}{2\pi}=T_{\rm ws}\sqrt{1-\frac{2Q^2}{r_c^2}}.
\end{equation}
The radial instability also appears directly in the transverse fluctuation sector of the string. Following again  Ref.~\cite{Giataganas:2026fop}, the canonically normalized zero-momentum mode of the unstable transverse fluctuation has
Hamiltonian
\begin{equation}
H_0=\frac12\left(p_\eta^2-\lambda^2\eta_0^2\right).
\end{equation}
The canonical transformation $\eta_0=\sqrt{\mu}\,y$ and $p_\eta=p/\sqrt{\mu}$ reproduces the inverted oscillator of Eq.~\eqref{IHO}.  
The unstable transverse mode therefore generates the same phase-space Rindler boost as the radial scattering problem. The same temperature $T_{\rm ind}$ is indeed recovered from the unstable transverse mode of the string, which universally obeys
\begin{equation}
\ddot\eta_0=\lambda^2\eta_0
\end{equation}
irrespective of the matter content. Its transmission and reflection probabilities obey the Boltzmann ratio of Eq.~\eqref{ratio}, with temperature $T_{\rm ind}=\lambda/(2\pi)$, even when the geometric worldsheet temperature differs from this scale. The greybody factors probe this radial instability, and their temperature is therefore $T_{\rm ind}$ in all cases.

\section{SM2. Kerr black holes of any spin}
\noindent
For Kerr at the equator, $g_{tt}=-(1-2M/r)$, $g_{t\phi}=-2Ma/r$, $g_{\phi\phi}=r^2+a^2+2Ma^2/r$ and $g_{rr}=r^2/\Delta$, with $\Delta=r^2-2Mr+a^2$. Eqs.~(\ref{circ}) give the radii of the prograde ($-$) and retrograde ($+$) circular photon orbits and their angular velocities,
\begin{equation}
r_c^{\mp}=2M\Big[1+\cos\Big(\tfrac23\arccos\big(\mp\frac aM\big)\Big)\Big],\qquad
\Omega_c^{\mp}=\pm\frac{M^{1/2}}{(r_c^{\mp})^{3/2}\pm aM^{1/2}} .
\end{equation}
Eq.~(\ref{lyap}) then takes the closed form~\cite{Giataganas:2026ctn}
\begin{equation}
\lambda^2=\frac{3\,\Delta(r_c)}{r_c^2\,(a^2+3r_c^2)}\,,\qquad T_{\rm ind}=\frac{1}{2\pi}\sqrt{\frac{3\,\Delta(r_c)}{r_c^2\,(a^2+3r_c^2)}},
\label{kerr}
\end{equation}
which holds for every spin $0\le a\le M$. It should be compared with the Hawking temperature,
\begin{equation}
T_H=\frac{\sqrt{M^2-a^2}}{4\pi M\big(M+\sqrt{M^2-a^2}\big)} .
\end{equation}

This has the following limits:
\begin{itemize}
\item \emph{Schwarzschild}, $a=0$: $r_c=3M$, $\lambda=1/(3\sqrt3M)$, $T_{\rm ind}=1/(6\sqrt3\pi M)$, and $T_{\rm ind}/T_H=4/(3\sqrt3)\simeq0.770$.
\item \emph{Prograde orbit near extremality}, with $\epsilon=\sqrt{1-a^2/M^2}\ll1$: $r_c=M[(1+2\epsilon/\sqrt3)+O(\epsilon^2)]$ and $\Delta(r_c)=M^2[\epsilon^2/3+O(\epsilon^3)]$, so that
\begin{equation}
\lambda=\frac{\epsilon}{2M}+O(\epsilon^2)=\kappa\,\big[1+O(\epsilon)\big],\qquad T_{\rm ind}=T_H\big[1+O(\epsilon)\big].
\end{equation}
The prograde ring falls into the near-horizon throat, and the two characteristic surface gravities therefore coincide at leading order. The fundamental zero-damped mode has ${\rm Im}\,\omega_0=-\epsilon/4M=-\pi T_{\rm ind}$~\cite{Giataganas:2026ctn}.
\item \emph{Retrograde orbit at extremality}: $r_c\to4M$, $\Delta\to9M^2$, so $\lambda\to3\sqrt3/(28M)$. Since $T_H\to0$, $T_{\rm ind}/T_H\to\infty$.
\end{itemize}

\paragraph*{Non-equatorial modes.} A mode $(\ell,m)$ is associated, in the eikonal limit, with a spherical photon orbit of inclination $L_z/L\simeq m/(\ell+\frac12)$~\cite{Yang:2012he}. Its exponent is the orbit-averaged Lyapunov exponent. The prograde and retrograde equatorial orbits bound it from below and above, respectively~\cite{Giataganas:2026ctn}. The induced temperature of any Kerr mode therefore lies between the two curves of Fig.~\ref{fig3}(a).

\section{SM3. Reflection amplitude and the resummed plunge waveform}
\label{app:reflection}
\noindent
We derive the relation between the reflection amplitude of the photon-ring barrier and the Fourier transform of the resummed plunge waveform.

The phase-space variables of Eq.~\eqref{[UV]} obey $\dot U=\lambda U$ and $\dot V=-\lambda V$.
Since $y=(U-V)/\sqrt{2\mu\lambda}$, the sign of $y$ is that of $-V$ in the distant past and that of $U$
in the distant future. A wave incident from the left therefore has $V>0$, while its reflected component
has $U<0$. Reflection thus selects $UV<0$. Incidence from the right reverses both signs.

In the $V$ representation, $U=i\partial_V$. It follows from Eq.~\eqref{HUV} that a stationary
mode of energy $E=\Omega-\mu$ obeys
\begin{equation}
i\lambda\left(V\frac{d}{dV}+\frac12\right)\phi_{\rm in}=E\phi_{\rm in}.
\label{EMincident}
\end{equation}
Writing $\varepsilon=(\Omega-\mu)/\lambda$, we take the incident mode to be $V^{-1/2-i\varepsilon}$ on $V>0$ and zero on $V<0$. With the phase convention $\langle U|V\rangle=e^{iUV}/\sqrt{2\pi}$, its reflected component is
\begin{equation}
\begin{aligned}
\phi_{\rm ref}(U)&=\frac{1}{\sqrt{2\pi}}\int_0^\infty
dV\,e^{iUV}V^{-1/2-i\varepsilon}=|U|^{-1/2+i\varepsilon}R(\varepsilon), \qquad U<0.
\end{aligned}
\label{EMreflected}
\end{equation}
The incident and reflected fluxes have magnitudes $\lambda$ and $\lambda|R|^2$, respectively. Setting $z=|U|V$, we obtain
\begin{equation}
\begin{aligned}
R(\varepsilon)=\frac{1}{\sqrt{2\pi}}\int_0^\infty dz\,z^{-1/2-i\varepsilon}e^{-iz}=\frac{e^{-i\pi/4-\pi\varepsilon/2}} {\sqrt{2\pi}}\, \Gamma\!\left(\frac12-i\varepsilon\right).
\end{aligned}
\label{EMreflection}
\end{equation}
On the transmitted branch $U>0$, the Fourier phase is instead $e^{iz}$.

For the principal families, $\omega_0=\mu-i\kappa/2$. Introducing $\varepsilon_H=(\omega-\mu)/\kappa$
and setting $z=Be^{-\kappa u}$ in Eq.~\eqref{fourier}, we find
\begin{equation}
\begin{aligned}
\psi(\omega)=\frac{A B^{i\varepsilon_H}}{\kappa\sqrt B}\int_0^\infty dz\, z^{-1/2-i\varepsilon_H}e^{-iz}=\frac{\sqrt{2\pi}\,A}{\kappa\sqrt B} B^{i\varepsilon_H}R(\varepsilon_H),
\end{aligned}
\label{EMplunge}
\end{equation}
which proves Eq.~\eqref{amplitudeidentity}. For real $\omega$, the factor $B^{i\varepsilon_H}$ is a phase, so that
\begin{equation}
\frac{\kappa^2 B}{2\pi|A|^2}|\psi(\omega)|^2=|R(\varepsilon_H)|^2=\frac{1}{1+e^{2\pi\varepsilon_H}},
\label{EMnormalized}
\end{equation}
is equal to  $|R|^2$ up to normalization.  This is not a coincidence: in both cases a power $U^{i\varepsilon}$ is continued
through a Rindler horizon, that of the photon ring for the greybody factor and that of the throat for the plunge. At the same physical frequency $\Omega=\omega$ and for a common center $\mu$, the two detunings satisfy $\varepsilon=(\kappa/\lambda)\varepsilon_H$. As $\lambda/\kappa\to1$, the normalized plunge spectrum and the quadratic-barrier reflectivity therefore agree
to leading order across the edge.

 
\section{SM4. Universal absorption oscillations and the Lifshitz--Kosevich factor}
\noindent
We now display explicitly the multipole dependence of the greybody factor $\Gamma_\ell(\Omega)$ and its edge $\mu_\ell$ in
Eq.~\eqref{main}. For a massless scalar on a four-dimensional, asymptotically flat, static and spherically symmetric black hole with a single unstable photon sphere, the eikonal edges satisfy $\mu_\ell\simeq(\ell+\tfrac12)\Omega_c$, where $\Omega_c$ is the angular velocity of the photon ring. At fixed incident frequency $\Omega$, Eq.~\eqref{main} thus weights each multipole as a Fermi--Dirac level of degeneracy $2\ell+1$, with $\Omega$ playing the role of the chemical potential. As $\Omega$ increases,
successive partial waves open and the absorption cross section 
\begin{equation} 
\sigma_{\rm abs}=\frac{\pi}{\Omega^2}\sum_{\ell=0}^{\infty} (2\ell+1)\Gamma_\ell(\Omega)
\end{equation}
oscillates about the geometric capture cross section $\sigma_{\rm geo}=\pi/\Omega_c^2$. As we show in SM5,  Poisson resummation over $\ell+\tfrac12$ gives for $\Omega\gg\Omega_c$ the formula  Eq.~\eqref{dHvA11},
\begin{equation} \label{dHvA}
\frac{\sigma_{\rm abs}}{\sigma_{\rm geo}}=1+4\sum_{k=1}^{\infty}(-1)^k
\frac{X_k}{\sinh X_k}\,  \frac{\sin(2\pi k\Omega/\Omega_c)}{2\pi k\Omega/\Omega_c} +\mathcal O\!\left(\frac{\Omega_c^2}{\Omega^2}\right),
\qquad
X_k=\frac{2\pi^2 k T_{\rm ind}}{\Omega_c}=\frac{\pi k\lambda}{\Omega_c},
\end{equation}
where the half-integer offset gives $(-1)^k$.  The finite width of the absorption edge gives the same factor $X_k/\sinh X_k$ that damps de~Haas--van~Alphen oscillations in the Lifshitz--Kosevich formula~\cite{lifshitz1956theory}. Here $\Omega_c$ sets the period in incident frequency, while $\lambda/\Omega_c$ fixes the relative harmonic amplitudes. 

The harmonic sum in Eq.~(\ref{dHvA}) can be performed using the Fourier expansion of the logarithmic derivative of the Jacobi theta function. With $q=\exp(-\pi\lambda/\Omega_c)=\exp(-2\pi^2 T_{\rm ind}/\Omega_c)$,
we obtain
\begin{equation}
\frac{\sigma_{\rm abs}(\Omega)}{\sigma_{\rm geo}}=1+\frac{2\pi T_{\rm ind}}{\Omega}
\frac{\vartheta_3'(\pi\Omega/\Omega_c,q)}{\vartheta_3(\pi\Omega/\Omega_c,q)}+O\!\left(\frac{\Omega_c^2}{\Omega^2}\right),\label{dHvA1}
\end{equation}
where the prime denotes differentiation with respect to the first argument.  The same logarithmic derivative of $\vartheta_3$ is not uncommon in string theory. For instance it appears in the one-loop charge response of a complex worldsheet fermion on a torus~\cite{Polchinski_1998}. It would be interesting to investigate whether its appearance here is related to the proposed stringy interpretation of the induced temperature $T_{\rm ind}$~\cite{Giataganas:2026ctn, Giataganas:2026fop}. Notice that using the cosine infinite product representation for the Jacobi theta function $\vartheta_3$, we find the following expansion of its logarithmic derivative 
\begin{equation}
\frac{\vartheta_3'(z,q)}{\vartheta_3(z,q)}=-\sum_{n=0}^{\infty}\big[\tan(z-i a_n)+\tan(z+i a_n)\big], \qquad a_n=\pi \frac{\lambda}{\Omega_c}\left(n+\frac{1}{2}\right).
\end{equation}
Hence, the poles (resonances)  of the absorption cross section  turn out to be  the eikonal  QNM frequencies
\begin{equation}\label{eq:qnm}
\Omega_{\ell n}=\Omega_c(\ell+\tfrac12)\pm i\lambda(n+\tfrac12).
\end{equation}
For large $\ell$ and fixed $n$, the lower-half-plane poles reproduce the eikonal QNM frequencies, while
the upper-half-plane poles are their complex conjugates. The imaginary parts $\lambda(n+\frac12)=2\pi T_{\rm ind}(n+\frac12)$ are exactly the fermionic Matsubara frequencies at temperature $T_{\rm ind}$. At this order, therefore, \eqref{dHvA1} is a Fermi--Dirac sum at $T_{\rm ind}$, with the overtones playing the role of the Matsubara modes.

For Schwarzschild, $\lambda=\Omega_c=(\sqrt{27}\,M)^{-1}$. The first harmonic of $\sigma_{\rm abs}-\sigma_{\rm geo}$ is
\begin{equation}
\delta\sigma_1=-\frac{2\pi\sqrt{27}}{\sinh\pi}\,\frac{M}{\Omega}\sin(2\pi\sqrt{27}\,M\Omega).
\label{eq:schw-first-harmonic}
\end{equation} 
Two observations follow. First, Eq.~\eqref{eq:schw-first-harmonic} recovers the empirical
formula of Ref.~\cite{Sanchez:1977si}. The Fermi--Dirac edge  explains the origin of the oscillation period and predicts its
amplitude without a fit through the Lifshitz--Kosevich factor. In units of the horizon radius $r_h=2M$, the predicted coefficient is $\pi\sqrt{27}/\sinh\pi=1.4135$, in agreement with the fitted value $A\simeq1.41$.  

Second, Eq.~\eqref{dHvA} gives a thermal interpretation of the universal high-frequency absorption  oscillations  of black holes.   The photon ring frequency $\Omega_c$ sets their oscillation period, and the induced temperature $T_{\rm ind}$ determines the damping of each harmonic through the Lifshitz--Kosevich factor. Expanding $X_k/\sinh X_k=2X_k\sum_{n=0}^{\infty}e^{-(2n+1)X_k}$, the $n=0$ term is the contribution of the first Regge pole to each harmonic, found in Refs.~\cite{Decanini:2011xi,Decanini:2011xw}. By Eq.~\eqref{qnm}, each exponential equals $e^{-|{\rm Im}\,\omega_n|t_k}$ at eikonal order, with $t_k=2\pi k/\Omega_c$: the fraction of the $n$-th mode's amplitude that remains after $k$ photon orbits. The Lifshitz--Kosevich factor thus resums the complete leading eikonal Regge-pole tower, whose damping rates are the fermionic Matsubara frequencies of Eq.~\eqref{main}. 
  
Figure~\ref{figS2} shows that the first two harmonics of Eq.~(\ref{dHvA})  already capture the dominant oscillations of the
Schwarzschild and near-extremal Reissner--Nordstr\"om absorption cross sections.

\section{SM5. Poisson resummation of the absorption cross section} 
\noindent
At fixed incident frequency $\Omega$, introduce the angular momentum $L=\ell+\tfrac12$, the position of the absorption edge
$L_c=\Omega/\Omega_c$, and its width $\Delta L=T_{\rm ind}/\Omega_c$. The eikonal greybody factor is
\begin{equation}
f(L)\equiv\Gamma_{L-1/2}(\Omega)=\frac{1}{1+\exp[(L-L_c)/\Delta L]}.
\end{equation}
Since $2\ell+1=2L$, Poisson resummation on the positive half-integer lattice gives
\begin{align}
\frac{\sigma_{\rm abs}}{\sigma_{\rm geo}}=\frac{1}{L_c^2}\left[I_0+2\sum_{k=1}^{\infty}(-1)^k I_k\right],
\label{eq:poisson-abs} \qquad 
I_k=\int_0^\infty 2L f(L)\cos(2\pi kL)\,dL .
\end{align}
The factor $(-1)^k$ comes from shifting the integer lattice by $\tfrac12$. At fixed $\Delta L$ and large $L_c$, the smooth term is $I_0=L_c^2+O(1)$, giving the geometric capture cross section.

For $k\geq1$, integration by parts gives
\begin{equation}
I_k=\frac{1}{\pi k}\int_0^\infty \bigl[L(-f'(L))-f(L)\bigr]\sin(2\pi kL)\,dL .
\end{equation}
Only the term proportional to $L(-f')$ grows with $L_c$. The derivative $-f'$ is localized within a width $\Delta L$ of
$L_c$, so replacing its prefactor $L$ by $L_c$ changes $I_k$ by $O(1)$. Writing $u=L-L_c$ and extending the lower limit to
$-\infty$ in this edge contribution, we use
\begin{equation}
\int_{-\infty}^{\infty} \frac{e^{2\pi iku}}{4\Delta L\cosh^2[u/(2\Delta L)]}\,du
=\frac{X_k}{\sinh X_k}, \qquad X_k=2\pi^2 k\,\Delta L .
\end{equation}
The kernel is even in $u$, so only the term proportional to $\sin(2\pi kL_c)$ survives. Hence
\begin{equation}
I_k=\frac{L_c}{\pi k}\frac{X_k}{\sinh X_k} \sin(2\pi kL_c)+O(1).
\end{equation}
Substitution into Eq.~\eqref{eq:poisson-abs} gives the harmonic expansion.

The same edge also gives the leading eikonal Regge poles. At fixed real $\Omega$, the zeros of $1+\exp[(L-L_c)/\Delta L]$ in the upper half of the complex $L$-plane are
\begin{equation}
L_n=L_c+i\pi(2n+1)\Delta L =L_c+i\left(n+\tfrac12\right)\frac{\lambda}{\Omega_c},
\qquad n=0,1,\ldots .
\end{equation}
Their contribution to the $k$th harmonic follows from
\begin{equation}
\frac{X_k}{\sinh X_k}=2X_k\sum_{n=0}^{\infty}e^{-(2n+1)X_k}.
\end{equation}
Indeed, with $t_k=2\pi k/\Omega_c$ the time for $k$ turns around the photon ring and $|\operatorname{Im}\omega_n|
\simeq(n+\tfrac12)\lambda$ the eikonal QNM damping rate,
\begin{equation}
e^{-(2n+1)X_k}=e^{-2\pi k\,\operatorname{Im}L_n} \simeq e^{-|\operatorname{Im}\omega_n|t_k}.
\end{equation}
For Schwarzschild, $X_k=\pi k$. The first Regge pole ($n=0$) gives the first-harmonic coefficient $-8\pi e^{-\pi}$~\cite{Decanini:2011xi} and the second-harmonic coefficient $+16\pi e^{-2\pi}$~\cite{Decanini:2011xw}. Summing the remaining eikonal poles increases the first-harmonic amplitude by $e^{-2\pi}/(1-e^{-2\pi})\simeq0.19\%$ relative to the first-pole result.

\end{document}